\documentclass[%
 reprint,
superscriptaddress,
 amsmath,amssymb,
 aps,
]{revtex4-2}

\usepackage{graphicx}% Include figure files
\usepackage{dcolumn}% Align table columns on decimal point
\usepackage{bm}% bold math
\usepackage{amssymb} % For \mathbb{Z} and other symbols
\usepackage[utf8]{inputenc} % Allow Unicode characters like π
\usepackage{hyperref}% add hypertext capabilities
\usepackage[mathlines]{lineno}% Enable numbering of text and display math
\usepackage{xcolor} % For \textcolor
\usepackage{braket} % For Dirac notation \ket, \bra, etc.
\newcommand{\ev}[1]{\langle #1\rangle}

\begin{document}

\preprint{APS/123-QED}

\title{Fractional and Integer Thouless Pumping in $\mathbb{Z}_N$ Lattice Gauge Theories on a Quantum Computer}

\author{Alexander Roth}
\affiliation{ICFO-Institut de Ciencies Fotoniques, The Barcelona Institute of Science and Technology, Av.\ Carl Friedrich Gauss 3, Castelldefels
(Barcelona) 08860, Spain}
\affiliation{Institut f\"ur Theoretische Physik, ETH Z\"urich, Wolfgang-Pauli-Str.\ 27, 8093 Z\"urich, Switzerland}
\author{Maciej Lewenstein}
\affiliation{ICFO-Institut de Ciencies Fotoniques, The Barcelona Institute of Science and Technology, Av.\ Carl Friedrich Gauss 3, Castelldefels
(Barcelona) 08860, Spain}
\author{Luca Barbiero}
\affiliation{Institute for Condensed Matter Physics and Complex Systems, DISAT, Politecnico di Torino, I-10129 Torino, Italy}

\date{\today}

\begin{abstract}
In $\mathbb{Z}_N$ lattice gauge theories (LGTs), dynamical matter can confine into gauge-neutral composites, mesons and baryons. We show that a link-dependent string tension alone, without any modulation of the matter, drives a Thouless pump of these composites. Gauss's law only allows pumping of whole composites for a unique gapped ground state. A fractional pump therefore requires degenerate ground states, which the cycle exchanges, making it a dynamical signature of degeneracy. We observe both whole and fractional meson pumping on IBM's \texttt{ibm\_kingston} quantum processor, for spinless fermions coupled to a $\mathbb{Z}_2$ gauge field. A four-link field pattern introduces a symmetry-protected topological phase of mesons, and a pump moves $\Delta Q= 1.98 \pm 0.01\,(\mathrm{stat.})$ fermions per cycle. A three-link pattern moves only half a meson, $\Delta Q= 0.99 \pm 0.01\,(\mathrm{stat.})$ after extrapolation to zero gate errors. We further derive a filling rule that forces nontrivial topology at odd baryon filling. Exact diagonalization and tensor-network simulations of $\mathbb{Z}_3$ and $\mathbb{Z}_4$ chains confirm the rules for baryons, including integer and fractional baryon pumps and end charges of half a baryon. Our results connect two fundamental phenomena of quantum matter, topological transport and confinement.
\end{abstract}
\maketitle

\section{Introduction}
Charge confinement in lattice gauge theories (LGTs) and the topological pumping of charge are two of the most fundamental organizing principles of quantum matter. They occur across physics, from high-energy~\cite{Greensite2011, Jackiw1976, Goldstone1981} to condensed-matter physics~\cite{coldea2010quantum, lake2010confinement, Sachdev2019}. Confinement means that a gauge charge cannot be isolated, an electric string cannot end in empty space, and a quark cannot leave its hadron~\cite{Wilson1974, kogut1979introduction}. Topological pumping guarantees that regardless of how a gapped system is altered, completing a closed adiabatic cycle necessarily transports a quantized charge through each unit cell~\cite{Thouless1983,Niu1984}. Despite their individual importance, the interplay of the two remains largely unexplored.

\begin{figure}[t]
    \centering
    \includegraphics[width=\linewidth]{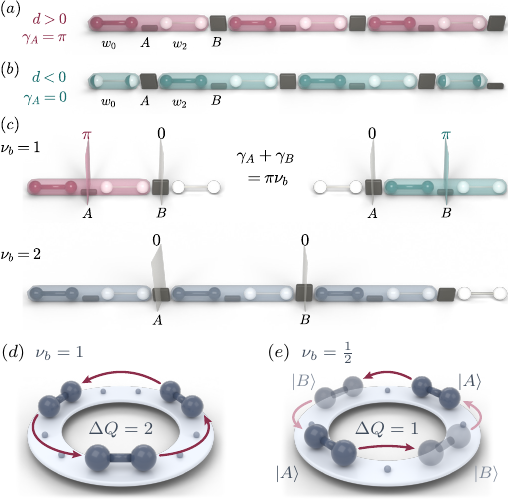}
    \caption{Spinless fermions (colored balls) coupled to a $\mathbb{Z}_2$ gauge field with a four-link field pattern $(h_w,\ \bar h(1-d),\ h_w,\ \bar h(1+d))$. Two fermions connected by a string form a meson. At half-filling, each cell holds on average one meson, which resonates across the weaker barrier, indicated by a cloud. (a) $A$ for $d>0$ or (b) $B$ for $d<0$. This is a Su--Schrieffer--Heeger chain of mesons. Wells are drawn as rods, colored when a string occupies them. Clouds symbolize the resonance of mesons between the two wells. (c) For $\nu_b$ odd, exactly one inversion center is nontrivial and topology is forced, highlighted with the four-link unit cell. (d) Schematics of the whole-meson pump on a ring. As the field slides one cell, every meson takes the place of its neighbor. (e) With only half a meson per cell, one cycle moves the system from ground state $\ket{A}$ into ground state $\ket{B}$. The initial state is recovered only after two pump cycles. Small dots in (d) and (e) are empty sites.}
    \label{fig:cartoon}
\end{figure}

LGTs promote the gauge field to a quantum degree of freedom and tie it to the matter field through Gauss's law~\cite{wegner1971duality,kogut1979introduction}. Their realization has become a cornerstone of quantum simulation~\cite{halimeh2025cold,banuls2020simulating,martinez2016real,yang2020observation,zhou2022thermalization,Wiese2013,Aidelsburger2022,Schweizer2019,barbiero2019coupling}. Digital simulations now reach beyond one hundred qubits~\cite{andrade2026dynamic}, and LGTs can, in turn, serve as a benchmark for quantum computers~\cite{huffman2022toward}. In one dimension, a single species of matter coupled to a $\mathbb{Z}_2$ gauge field confines into mesons at any finite string tension, as shown theoretically~\cite{borla2020confined,PhysRevLett.127.167203}, and confinement has been observed in trapped-ion and superconducting quantum simulators~\cite{tan2021domain, Mildenberger2025} and recently in two dimensions~\cite{Cochran2025}. For $\mathbb{Z}_N$ theories, the composite itself changes. As every fermion adds one unit of flux, the string can only end after $N$ fermions. Therefore, Gauss's law binds $N$ fermions into baryons.

Quantum simulators have also implemented a wide variety of topological phenomena, ranging from single-particle topological phases~\cite{atala2013direct, aidelsburger2013realization, miyake2013realizing, jotzu2014experimental, aidelsburger2015measuring, stuhl2015visualizing, mancini2015observation, flaschner2016experimental, wang2009observation, hafezi2013imaging, rechtsman2013photonic, roushan2014observation} to interacting symmetry-protected topological (SPT) phases~\cite{deLeseleuc2019, sompet2022realizing, edmunds2025symmetry} and topologically ordered states of a $\mathbb{Z}_2$ gauge theory~\cite{satzinger2021realizing, iqbal2024non}. A recurring theme is the pump proposed by Thouless, which can be understood as the one-dimensional analog of the integer quantum Hall effect~\cite{Thouless1983, thouless1982quantized}. It has been realized using ultracold atoms~\cite{Lohse2016,Nakajima2016,Lu2016,Schweizer2016,Lohse2018,Nakajima2021,Minguzzi2022,Dreon2022,walter2023quantization,viebahn2024interactions}, photons~\cite{Kraus2012,Zilberberg2018,Cerjan2020,jurgensen2021quantized,Jurgensen2023}, superconducting circuits~\cite{tao2025emulating,liu2025interplay}, single spins~\cite{Ma2018}, and mechanical systems~\cite{Grinberg2020}; see also Ref.~\cite{Citro2023}. Interactions can break the quantization of a pump~\cite{nakagawa2018breakdown, walter2023quantization} or restore it~\cite{arguello2024stabilization}, a pump can be found where the non-interacting system has none~\cite{bertok2022splitting, viebahn2024interactions}, and bound pairs can be pumped as a whole~\cite{tao2025emulating}. Yet most of this work concerns single-particle band topology. In interacting systems, the pump is driven either by externally controlled, classical parameters, with only the matter field quantum, or by the self-consistent dynamics of a coupled atom–cavity system~\cite{Dreon2022}.

The concept of fractional pumping goes beyond this picture. For a unique and gapped ground state, the charge per cycle is a Chern number and therefore an integer, both with and without interactions~\cite{Niu1984, niu1985quantized}. Ground-state degeneracy is needed to realize a fractional charge, as a cycle maps one ground state onto another, with the system returning to its initial state only after several cycles. This way, the degenerate states share an integer Chern number equally, just as in the fractional quantum Hall (FQH) effect~\cite{tsui1982two,laughlin1981quantized,laughlin1983anomalous,niu1985quantized}. In contrast to SPT phases, FQH states possess intrinsic topological order, which requires no symmetry and is robust against any weak local perturbation~\cite{wen1990ground}. In one dimension, the degeneracy instead arises from a broken translation symmetry, yet on a thin torus an FQH state reduces to such a crystal~\cite{seidel2005incompressible,bergholtz2008quantum}. Therefore, the fractional charge is a direct fingerprint of the many-body ground state that no band insulator can have. Fractional pumping has been observed for solitons in photonic waveguides, where the fraction originates from a mean-field nonlinearity~\cite{Jurgensen2023}.

Here we connect the phenomena of topological Thouless pumping and confinement. We observe that Gauss's law determines the unit of charge, meaning that in a gauged chain, the composite, rather than the fermion, is the natural unit of charge~\cite{borla2021gauging}. For a $\mathbb{Z}_N$ LGT, we find that the Chern number of any pump is a multiple of $N$, a unique and gapped ground state pumps whole baryons, and a fractional pump of baryons is possible only for a degenerate ground-state manifold. Thus, confinement changes the meaning of the pumped charge. While one fermion per cycle is an integer for free fermions, it is half a meson in a $\mathbb{Z}_2$ gauge theory, and it can only be pumped with a degenerate ground-state manifold. Using a generalization of the Resta operator~\cite{resta1998quantum, resta1999electron}, we turn the Lieb--Schultz--Mattis (LSM) constraint~\cite{lieb1961two, oshikawa2000commensurability} into a baryon filling rule for topology.

We test these rules in the simplest LGT coupled to matter, the $\mathbb{Z}_2$ LGT with spinless fermions. In LGTs, SPT phases have so far been obtained through spontaneous ordering of the gauge
field~\cite{gonzalez2020robust, domanti2026symmetry} or by coupling intrinsically topological matter to a gauge field~\cite{magnifico2019symmetry, magnifico2019zn}. We do not build the topology into the matter field. There is no superlattice potential and no density interaction, and the only control parameter is a link-dependent electric string term. A four-link unit cell realizes an effective Su--Schrieffer--Heeger-like (SSH) chain~\cite{su1979solitons} with mesons as its elementary constituents. In contrast to the uniform $\mathbb{Z}_2$ LGT~\cite{borla2020confined}, its phase diagram contains two inversion-protected topological meson phases, separated by a spontaneously symmetry-broken meson crystal. An adiabatic loop around the crystal pumps exactly one meson ($\Delta Q=2$ fermions) per cycle, with Gauss's law itself enforcing the evenness. On IBM's \texttt{ibm\_kingston} processor, we obtain $\Delta Q=1.98\pm0.01\,(\mathrm{stat.})$ fermions per cycle, in agreement with our classical simulation, while an inversion-symmetric null loop gives $|\Delta Q| < 0.05$. A three-link pattern, whose ground state is a twofold degenerate meson crystal, pumps half a meson per cycle. On the same processor, we record 
$\Delta Q=0.99\pm0.01\,(\mathrm{stat.})$ upon extrapolation to zero gate noise for two separate \(12\)-qubit loops and track the crystal over two cycles using \(24\) qubits. A single cycle transforms each ground state into its counterpart, and only the second cycle returns the system to its initial state. Consequently, we detect both the fractional charge and the underlying ground-state exchange driving it. Simulations of $\mathbb{Z}_3$ and $\mathbb{Z}_4$ chains confirm the baryon rules, including pumps of one-third and one-half of a baryon. In a gauge theory with dynamical matter, the confined composites, not the elementary particles, carry the pumped charge.

The paper is organized as follows. Section~\ref{sec:UnitofCharge} derives the unit of charge and the filling rule. Section~\ref{sec:SPT} shows the meson chain and its topology. Section~\ref{sec:integer} presents the integer pump and Sec.~\ref{sec:fractionalpump} the fractional pump, each from theory to its realization on the quantum processor. Section~\ref{sec:ZN} gives $\mathbb{Z}_3$ and $\mathbb{Z}_4$ examples of the rules derived in Sec.~\ref{sec:UnitofCharge}.

\section{Model and Unit of Charge}
\label{sec:UnitofCharge}
We consider a chain of spinless fermions $c_i$ that live on sites and are coupled to $\mathbb{Z}_N$ gauge fields with clock and shift operators $E_jU_j=\omega U_jE_j$, $\omega= e^{2\pi i/N}$. The latter live on the links between sites $j$ and $j+1$. $E_j=\omega^{e_j}$ measures the flux encoded as a phase, with $e_j\in\{0,1,\dots, N-1\}$ being the electric flux on link $j$. $U_j$ changes the flux by one unit, $U_j\ket{e_j}=\ket{e_j+1 \bmod N}$. The Hamiltonian then reads:
\begin{align}
 H_N = -t\sum_{j}\big(c_{j+1}^\dagger U^\dagger_jc_{j} + \mathrm{h.c.}\big) - \frac12\sum_{j}h_j(E_j+E_j^\dagger), \label{eq:HZN}
\end{align}
where physical states fulfill Gauss's law $e_j-e_{j-1}\equiv n_j\bmod N$. Therefore, every fermion is the end of an electric string with string tension $\propto h_j$. As a result, for any $h_j>0$, fermions confine into baryons~\cite{pisarski2021remarks, roy2024zn}. 

\subsection{Pumped charge in units of baryons}
We twist every hop across a cut $\Sigma$ by $e^{ia}$. Then, following the flux-insertion argument of Refs.~\cite{oshikawa2000commensurability,oshikawa2006fractionalization}, the 't~Hooft operator $E_\Sigma=\prod_{l\in\Sigma} E_l$ multiplies each such hop by $\omega$ and commutes with all other terms, so
\begin{align}
    E_\Sigma^\dagger H_N(a)E_\Sigma=H_N(a+2\pi/N).
    \label{eq:thooft}
\end{align}
Assuming the pump $H_N(a,\phi)$ features a gapped ground-state manifold, the Berry curvature over the torus parametrized by the twist $a$ and the pump parameter $\phi$ is periodic in $a$ with a period of $2\pi/N$. As a result, the fermion Chern number, counting the twist-averaged number of fermions pumped through $\Sigma$ per adiabatic cycle, is 
\begin{align}
    C_f=N\,C_b,\qquad C_b\in\mathbb{Z}.
  \label{eq:CfN}
\end{align}
Thus, a unique and gapped ground state pumps whole baryons. 
Furthermore, a $g$-fold degenerate manifold whose states carry $Q$ fermions through the cut must satisfy~(Appendix~\ref{App:Derivations})
\begin{align}
    gQ \in N\mathbb{Z}.
    \label{eq:dQNZ}
\end{align}
Reading this in the other direction turns a pumped charge into a probe of the ground state. A charge $Q$ that is not a multiple of $N$ forbids a unique and gapped ground state, with the smallest compatible degeneracy being $g=N/\text{gcd}(N,Q)$. 
In 1D, $\Sigma$ is a single link, and for $N=2$, $E_\Sigma=\sigma_r^x$, and $C_m\equiv C_b$ counts mesons.

\subsection{Lieb--Schultz--Mattis in baryon units}
On a ring of $L$ sites (and $L$ links) and $M$ cells, we define the twist operator
\begin{align}
  \mathcal{U}_r = E_r^{-1} \exp\Big(\frac{2\pi i}{NL} \sum_i x_i n_i\Big),
  \label{eq:Gc}
\end{align}
where the positions $x_i=(i-r-1)\bmod L$ are measured relative to a seam link $r$. $\mathcal{U}_r$ alters the system's energy by $O(1/L)$. It also shifts the momentum by $T\,\mathcal{U}_r\,T^{-1} = e^{-2\pi i\nu_b}\mathcal{U}_r$, where $T$ translates by one unit cell, $\nu_b = N_f/(NM)$ being the number of baryons per cell and $N_f$ the number of fermions. Therefore, the existence of a unique, gapped ground state requires $\nu_b \in \mathbb{Z}$. This constitutes the LSM argument~\cite{lieb1961two,oshikawa2000commensurability} generalized to a charge whose smallest local unit is $N$.

\subsection{Filling rule for topology}
For integer $\nu_b$, a unique, gapped ground state, and bond-centered inversion symmetry, the Berry phases $\gamma(r)\in\{0,\pi\}$, obtained via a baryon twist, $e^{i\theta/N}$, at the two inversion centers $r_1$ and $r_2$ of a unit cell, satisfy
\begin{equation}
  \gamma(r_1)+\gamma(r_2)\equiv\pi\,\nu_b\pmod{2\pi}.
  \label{eq:sumrule}
\end{equation}
For odd $\nu_b$, exactly one inversion center is nontrivial, while for even $\nu_b$, both centers must be simultaneously trivial or nontrivial. Consequently, an open chain terminating at a nontrivial inversion center hosts an end charge of half a baryon, i.e., $N/2$ fermions modulo $N$ (Appendix~\ref{app:zn}). Equation~\eqref{eq:sumrule} allows us to force topology using only the field pattern.

\section{Field-Induced SPT Phase of Mesons}
\label{sec:SPT}
\subsection{Model}
For $N=2$, Eq.~\eqref{eq:HZN} is the $\mathbb{Z}_2$ LGT of Refs.~\cite{borla2020confined, PhysRevLett.127.167203} with link-dependent electric field $h_j$
\begin{align}
    H=-t\sum_{j}\big(c_{j+1}^\dagger\sigma^z_jc_{j}+\mathrm{h.c.}\big)-\sum_{j}h_j\sigma^x_j,
  \label{eq:Hamiltonian}
\end{align}
with the physical sector $G_i=\sigma^x_{i-1}(-1)^{n_i}\sigma^x_i=+1$. For every $h_j>0$, the fermions confine into mesons~\cite{borla2020confined}. We use a four-link unit cell 
\begin{align}
    (h_{4j},h_{4j+1}, h_{4j+2}, h_{4j+3})=(h_w, \bar h(1-d), h_w, \bar h(1+d))
\end{align} 
at half-filling, i.e., $\nu_b=1$ meson per cell, with $t=1$.

For $h_w<\bar h(1\pm d)$, the mesons live on the energetically more favorable wells, while the barriers act as bonds between neighboring wells. Similarly to an atom in a double well, the meson resonates between the two wells separated by the weaker barrier, $A$ for $d>0$ and $B$ for $d<0$, as depicted in Figs.~\ref{fig:cartoon}(a) and \ref{fig:cartoon}(b). This resonance can be seen as the hopping along the stronger bond of the SSH chain, so the two phases are the two dimerizations, exchanged by $d\to-d$.

Just as in the SSH model, the dimerizations map onto each other through translation by two links. Therefore, they are distinct phases only with respect to an inversion center. 

For all numerical simulations concerning $\mathbb{Z}_2$, we solve Gauss's law exactly and use the dual chain in which fermions manifest themselves as domain walls of the link field (Appendix~\ref{app:numerics}).

\subsection{Phase diagram}
\begin{figure}
    \centering
    \includegraphics[width=\linewidth]{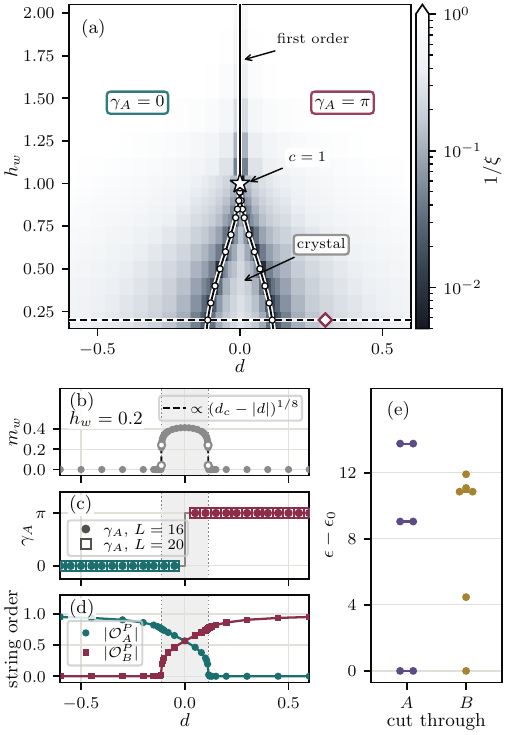}
    \caption{(a) Phase diagram of Eq.~\eqref{eq:Hamiltonian} with unit cell $(h_w,\ \bar h(1-d),\ h_w,\ \bar h(1+d))$ and $t = \bar h = 1$. The inverse correlation length $1/\xi$ of the infinite chain (iDMRG). The two dimerized phases ($\gamma_A=0,\pi$) are separated by a crystal whose Ising boundaries meet at $h_w = \bar h$ with central charge $c=1$. For $h_w > \bar h$, $d=0$ is a first-order line.
    Along the $h_w=0.2$ line, (b) shows the crystal order parameter $m_w=\tfrac14|(\langle \sigma^x_{w_0} \rangle -\langle \sigma^x_{w_2} \rangle)|$, (c) the meson Berry phase on rings $L=16,20$ links, and (d) the string order parameter, plotted at block length $\ell=400$ in the infinite chain. (e) The entanglement spectrum is shown at $d=0.3$ and $h_w=0.2$ for a cut through barrier $A$ or $B$, restricted to whole mesons on both sides. The Berry phase at $d=0$ is undefined as symmetry requires $\gamma_A=\gamma_B$, which contradicts Eq.~\eqref{eq:sumrule} at $\nu_b=1$.}
    \label{fig:phasediagram}
\end{figure}
Figure~\ref{fig:phasediagram}(a) shows the inverse correlation length of the infinite chain in the $(d, h_w)$ plane using the infinite density-matrix renormalization group (iDMRG, $\chi=512$; except for the $c=1$ point, as it is not converged). As $d\rightarrow -d$ is a translation by two links, the bulk properties are symmetric. In the thermodynamic limit (TDL), the $d=0$ line never has a unique gapped ground state. For $h_w < \bar h$ and small enough $|d|$, the mesons can lower their energy by localizing in one well type ($w_0=4j$ or $w_2=4j+2$), thereby breaking inversion symmetry, which results in a meson crystal with order parameter $m_w=\tfrac14|(\langle \sigma^x_{w_0} \rangle -\langle \sigma^x_{w_2} \rangle)|$ [Fig.~\ref{fig:phasediagram}(b)]. The crystal shrinks for $h_w\rightarrow \bar h$ and both branches meet at the $c=1$ critical point at $h_w=\bar h$. For $h_w > \bar h$, the two dimerized phases are separated by a first-order line, as $\xi$ stays finite here and $\partial E/\partial d$ jumps across it. 

\subsection{Topology of the meson chain}
To characterize the two dimerized phases, we use three diagnostics, all formulated in terms of mesons rather than fermions. 

Firstly, we look at the meson Berry phase $\gamma_r$. The hop across barrier $r$ is twisted by $e^{i\theta/2}$ on a ring, so that a meson encircling the ring once acquires the phase $e^{i\theta}$. The meson Berry phase $\gamma_r$ is quantized to 0 or $\pi$ by inversion about the bond center $r$~\cite{hatsugai2006quantized}. In Figs.~\ref{fig:phasediagram}(a) and \ref{fig:phasediagram}(c), we find, for every $h_w\in[0,2]$, $\gamma_A=0$ for $d<0$ and $\gamma_A=\pi$ for $d>0$ (exact diagonalization (ED) on rings with $L=16,20$). On a finite ring, the crystal phase shows up as an almost symmetric superposition of its two ordered configurations, so within the dome, $\gamma_A$ takes the value of the neighboring dimerized phase.

The two dimerizations are also distinguished by nonlocal string order, which counts the parity of whole mesons~\cite{den1989preroughening, julia2022revealing, anfuso2007string}. We define it as 
\begin{align}
    \mathcal{O}_c^P = \langle P^+_{a-1}i^{N_{[a,b]}}P^+_b\rangle, \quad P^+_j= \tfrac12(1+\sigma^x_j),
\end{align}
where $N_{[a,b]}=\sum_{i=a}^{b}n_i$ is the number of fermions in the block $[a,b]$. The two barriers \(a-1\) and \(b\) are of the same type as \(c\). By Gauss’s law, the endpoint projectors enforce an even number of fermions within the block, such that \(i^{N_{[a,b]}}=(-1)^{N_{[a,b]}/2}=(-1)^{N_{\mathrm{mesons}}}\) measures the meson parity. The projectors $P^+_j$ ensure that no string enters the block. A non-zero value signals long-range order. In Fig.~\ref{fig:phasediagram}(d), we find that for each dimerization, exactly one string order operator stays finite, $|\mathcal{O}_B^P|$ for $d>0$ and $|\mathcal{O}_A^P|$ for $d<0$, while both stay finite in the crystal as it breaks the inversion that distinguishes them.

Looking at the entanglement spectrum in Fig.~\ref{fig:phasediagram}(e), we find results consistent with the string order~\cite{li2008entanglement, pollmann2010entanglement, turner2011topological, turner2010entanglement}. The plot shows the entanglement energies $\epsilon_i=-\ln\lambda_i$, where $\lambda_i$ are the eigenvalues of the reduced density matrix. For a cut through $A$, we find twofold degeneracy for every level in the no-flux sector, the entanglement signature of an inversion-protected SPT phase~\cite{pollmann2012detection}, while a cut through $B$ separates whole dimers and cuts no resonating mesons. For $d<0$, the roles are reversed.

\section{Integer Meson Pump}
\label{sec:integer}
\subsection{Theory}
\begin{figure}
    \centering
    \includegraphics[width=\linewidth]{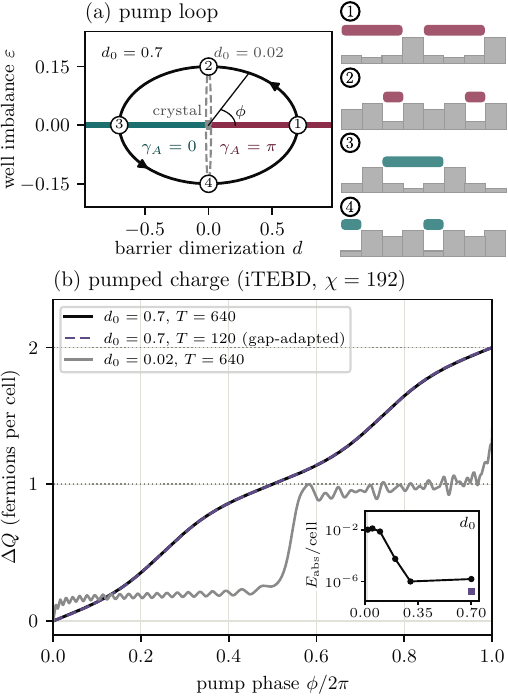}
    \caption{Quantized Thouless pump of mesons ($h_w=0.2, \bar h= 0.5$): (a) The pump loop $d=d_0\cos\phi$, $\varepsilon=\varepsilon_0 \sin\phi$, where $\varepsilon$ breaks inversion symmetry $(h_w+\varepsilon,\ \bar h(1-d),\ h_w-\varepsilon,\ \bar h(1+d))$. For $\varepsilon=0$, the two phases are separated by a crystal for $|d|< d_c=0.02135(5)$. 
    (b) Pumped charge per cell along one cycle (iTEBD). Both schedules move $\Delta Q=2.00$ fermions, while the loop through the crystal is not adiabatic ($\Delta Q\approx1.41$; $\Delta Q\approx1.92$ from the other crystal). The inset shows the absorbed energy per cell over one cycle. It drops from $\sim10^{-2}$ to $\sim10^{-6}$ once the loop is sufficiently far from the crystal ($T=640/t$; square: gap-adapted, $T=120/t$).}
    \label{fig:topology}
\end{figure}

In the meson lattice, the dimerization $d$ breaks the inversion about a well center. However, it keeps the inversion about the bond center, which quantizes the Berry phase and protects the two SPT phases. To connect the two phases without closing a gap, we need to additionally break the bond inversion. We introduce a well imbalance $\varepsilon$~\cite{rice1982elementary} such that the four-link unit cell becomes $(h_w+\varepsilon,\ \bar h(1-d),\ h_w-\varepsilon,\ \bar h(1+d))$. We can find an adiabatic loop in the $(d,\varepsilon)$ plane parametrized by $\phi$
\begin{align}
    d=d_0\cos\phi, \quad \varepsilon=\varepsilon_0\sin\phi,
\end{align}
with $\varepsilon_0=0.15$ throughout. For $d_0>d_c$, the loop encircles the crystal phase and the meson Berry phase $\gamma_A$ winds once during one cycle. Therefore, the $(\theta,\phi)$ Chern number is $C_m=1$ and one meson is pumped per cell. For $h_w=0.2$, $\bar h=0.5$, the crystal occupies $|d|<d_c=0.02135(5)$, where we found $d_c$ using the finite-entanglement scaling of $\xi$ with variational uniform matrix product states (VUMPS; Appendix~\ref{app:numerics}). We use $\bar h =0.5$ because it improves adiabaticity. 
We employ infinite time-evolving block decimation (iTEBD, $\chi=192$) on the infinite chain to simulate the pump. We measure the pumped charge 
\begin{align}
    \Delta Q(t)=\int_0^t \bar J(t')\,dt',
\end{align} 
where $\bar J$ is the fermion current averaged over the four-link unit cell. The energy absorbed per cell per cycle is defined as $E_{\rm abs}=\ev{H(0)}_{\psi(T)}-E_0$ with $E_0$ the ground-state energy per cell of $H(0)$. For the smooth cycle, $\phi(t)=2\pi(s-\sin (2\pi s)/2\pi)$ with $s=t/T$. The gap-adapted pump holds the adiabaticity parameter $\dot{\phi}\sum_{n}|\langle n|\partial_\phi H|0\rangle|/(E_n-E_0)^2$ constant, where $\ket{n(\phi)}$ and $E_n(\phi)$ are the eigenstates and eigenvalues of $H(\phi)$, and is subsequently smoothed to ensure vanishing initial and final velocities. The smallest gap along the loop is $\Delta_\text{min} \approx 0.70t$ at $\phi\approx0.36\pi$ and its symmetry partners $0.64\pi$, $1.36\pi$, $1.64\pi$ (rings, $L = 16$), setting the cycle time. For $d_0=0.7$, a loop that encloses the crystal moves $\Delta Q=1.999$ fermions per cycle per cell with duration $T= 640/t$. A gap-adapted cycle reaches the same value for $T=120/t$. The transport quantization breaks down for $d_0<d_c$ as the cycle crosses the $\varepsilon=0$ line inside the crystal. Therefore, the ground state becomes twofold degenerate in the TDL, so no finite cycle time is adiabatic. For $d_0=0.02$, the moved charge is neither quantized nor a property of the loop itself. Starting in either of the two crystal ground states yields  $\Delta Q\approx 1.4$ or $\Delta Q\approx1.9$ (both $\pm0.05$), and the absorbed energy is almost four orders of magnitude larger than for the quantized pump. The evolution of the pumped charge is visible in Fig.~\ref{fig:topology}(b), and its inset shows that the heating during the cycle is close to 0 for large enough $d_0$ ($1.6\times10^{-7}$ for $d_0=0.7$ with the gap-adapted schedule).

\subsection{Experimental realization on a quantum processor}
\label{subsec:integerQPU}
Because the dual chain fulfills Gauss's law by construction, no gauge violations can occur. To implement this chain on a digital quantum simulator, we map each link to one qubit. After applying a Hadamard gate on every qubit, every second-order Trotter step consists of single-qubit rotations and $2L$ $CZ$ gates at $CZ$ depth 4 on a ring (Appendix~\ref{app:hardwaredetails}). The $h$-fields enter through single-qubit rotations. While the Trotter step respects Gauss's law, it slightly violates fermion-number conservation ($<1\%$ for $\tau=0.5/t$). 

\begin{figure}[t]
    \centering
    \includegraphics[width=\linewidth]{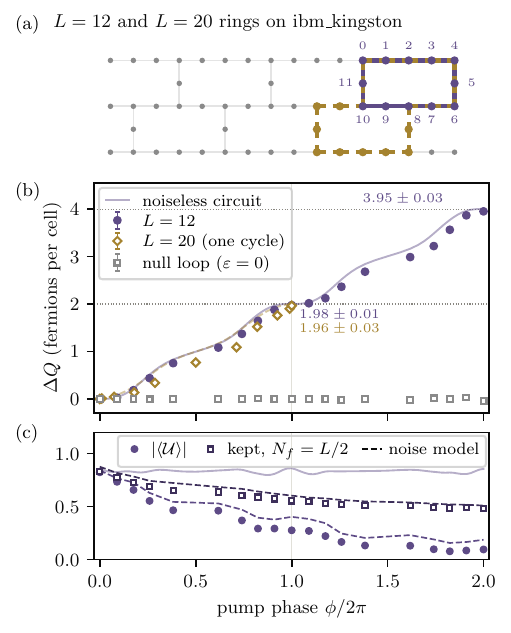}
    \caption{Experimental implementation of the integer Thouless pump on \texttt{ibm\_kingston} (Heron r2). (a)~Qubit layout for $L=12,20$. (b)~Pumped charge along Fig.~\ref{fig:topology}'s $d_0=0.7$, $\varepsilon_0=0.15$ path ($h_w=0.2, \bar h= 0.5$). Each point is measured through a separate circuit with $10^4$ ($L=12$) or $2.5\times10^4$ ($L=20$) shots and post-selection on $N_f=L/2$. Lines represent the same circuit without noise. $L=12$ reaches $\Delta Q= 1.98\pm0.01$ ($3.95\pm 0.03$) for one (two) cycles while $\Delta Q=1.96\pm0.03$ for $L=20$ after one cycle (noiseless: $2.00$, $4.00$, $1.99$). The inversion-symmetric null loop gives $|\Delta Q| <0.05$ throughout the two cycles. Error bars are shot noise only.
    (c)~Resta contrast $|\langle \mathcal{U}\rangle|$ (circles) and fraction of shots kept after post-selection (squares) for $L=12$; compared with the noise model (dashed). The light purple line is the noiseless contrast.}
    \label{fig:implementation}
\end{figure}

We ran the pump cycle on IBM's superconducting platform \texttt{ibm\_kingston} (Heron r2)~\cite{IBMQuantumHeron, JavadiAbhari2024Qiskit}. The smallest heavy-hex lattice loop has 12 qubits [Fig.~\ref{fig:implementation}(a)]. The circuit prepares one meson per cell in a product state with a string over barrier $A$ by applying an $X$ gate on qubits $4j+1$. It prepares the ground state and drives the cycle of Fig.~\ref{fig:topology}(a) using the gap-adapted schedule and second-order Trotterization with $\tau=0.5/t$. The state is prepared using four Trotter steps with optimized angles, and one cycle takes $T=18/t$, requiring  960 (1824) $CZ$ gates for one (two) cycles. For $L=20$, we use $T=30/t$, which requires 3200 $CZ$ gates (Appendix~\ref{app:hardwaredetails}). The qubits are then read out in the $Z$ basis and the pumped charge can be derived from the phase of the twist operator of Eq.~\eqref{eq:Gc} for $N=2$ and seam $r=L-1$~\cite{resta1998quantum,resta1999electron}. The polarization in units of mesons per cell is $P = \arg\langle \mathcal{U}\rangle/2\pi$, and $\Delta Q= 2\Delta P$. We take 19 points along two cycles for $L=12$ and 11 points along one cycle for $L=20$, each from a separate, truncated circuit. Only shots with $N_f = L/2$ domain walls are kept. 

As shown in Fig.~\ref{fig:implementation}(b), the charge is quantized on the quantum processing unit (QPU) with $\Delta Q=2\Delta P=1.98\pm0.01\,(\mathrm{stat.})$ after one cycle and $\Delta Q=3.95\pm0.03\,(\mathrm{stat.})$ after two for $L=12$. The noiseless simulations give $2.00$ and $4.00$. A loop that maintains inversion symmetry forces $\Delta Q=0$. Our cycle with $d = 0.45 + 0.25\cos\phi$ and $\varepsilon = 0$ is in good agreement, yielding $|\Delta Q| < 0.05$ (consistent with $\Delta Q=0$) throughout the loop. Noise biases the polarization mid-cycle. However, the value at the end stays quantized. The noise's main effect is a reduced contrast $|\langle \mathcal{U}\rangle|$, which falls from $\approx0.8$ to $0.28$ after one cycle and $0.10$ after two [Fig.~\ref{fig:implementation}(c)]. This qualitatively follows our noise model, which predicts a higher contrast of $0.40$ and $0.19$ (Appendix~\ref{app:hardwaredetails}). One cycle for $L=20$ gives $\Delta Q = 1.96 \pm 0.03$, which is in agreement with the noiseless circuit (1.99).

\section{Fractional Meson Pump}
\label{sec:fractionalpump}
\subsection{Theory}
\label{subsec:fractionaltheory}
By Eq.~\eqref{eq:dQNZ}, we can only pump an odd number of fermions for a degenerate ground state, and the LSM constraint of Sec.~\ref{sec:UnitofCharge}B forces one if $\nu_b$ is not an integer, provided the system stays gapped. We slide a field of period $P$ along a chain
\begin{align}
      h_j(\phi)=\bar h-\Delta\cos\Big(\frac{2\pi j}{P}-\phi\Big).
  \label{eq:hslide}
\end{align}
As a two-link pattern only retraces its path, $\cos(\pi j-\phi)=(-1)^j\cos\phi$, the smallest nontrivial period is $P=3$. We place one fermion per cell, yielding $\nu_b=1/2$, and use $\bar h=0.45$ and $\Delta=0.9$ ($t=1$). The ground state is a crystal with period 6 and two partners, $A$ and $B\equiv TA$. One cycle slides the field by three links and pumps one fermion, i.e., half a meson [Fig.~\ref{fig:znfigur}(b)]. The Chern number computed on rings is $C_f=2$, one fermion per state, and the gap above the degenerate manifold survives the TDL (Appendix~\ref{app:zn}). The doublet carries $C_m=1$, which is shared between its two states equally, similar to the two ground states of a bosonic $\nu=1/2$ Laughlin state on a torus~\cite{niu1985quantized,wen1990ground}. Using iTEBD ($\chi=192$, $T=400/t$), we find that one cycle moves $\Delta Q=1.000$ fermions and ends in crystal $B$ (Appendix~\ref{App:pumpschedule}).

While fractional pumping from degenerate density waves is known~\cite{grusdt2014realization, zeng2016fractional}, the degeneracy here is forced by Gauss's law. One fermion per cell is an integer filling and would allow a unique gapped ground state without the gauge field.

\subsection{Experimental realization of a fractional pump on a quantum processor}
\label{subsec:halfQPU}
The circuit from Sec.~\ref{subsec:integerQPU} also implements the fractional pump, as only the rotation angles are modified. We map the three-link field of Eq.~\eqref{eq:hslide} to rings of $L=12$ and $L=24$ qubits containing one fermion per cell ($\nu_b=1/2$). At these fields, one link per cell has $h_j\le0$ throughout the loop. The mesons remain confined, since a string across a unit cell costs $2\sum_j h_j=6\bar h$ for every $\phi$, and the gap above the two crystals stays open along the whole cycle. The initial state is one of the two degenerate meson crystals. We prepare it from a product state by applying an $X$ gate to every sixth qubit, followed by two Trotter steps using optimized angles. A single cycle requires $T=18/t$, equivalent to 30 Trotter steps, and executing two cycles on $L=24$ qubits requires 2976 $CZ$ gates (Appendix~\ref{app:hardwaredetails}).

\begin{figure}
    \centering
    \includegraphics[width=\linewidth]{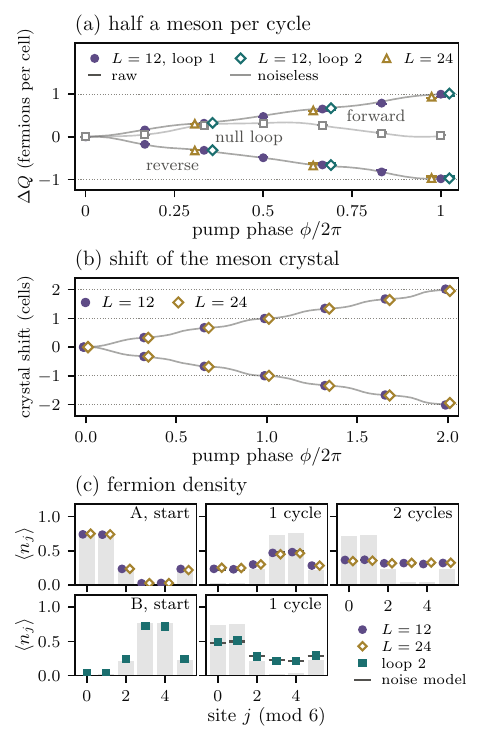}
    \caption{Half-meson pump on \texttt{ibm\_kingston} (three-link field, $\bar h=0.45$, $\Delta=0.9$, one fermion per cell). (a) Pumped charge along one cycle, for the forward, reverse, and null loops of the field. We show two $L=12$ loops with no common qubits, both starting from crystal $A$, and an $L=24$ ring. Symbols: linear extrapolation from normal and doubled $CZ$ noise; bars: values without extrapolation; lines: noiseless circuit, $L=12$. (b) Displacement of the meson crystal over two pump cycles. We used the phase of its density wave as an observable, without extrapolation. Up: forward cycle; down: reverse cycle ($L=12$). (c) Local fermion density at the start, after one cycle (both loops) and after two cycles (loop 1 and $L = 24$), averaged over equivalent sites of the six-site crystal, starting from crystal $A$ (upper row) and from its partner $B$ (lower row). Bars: noiseless circuit; dark lines: circuit with simulated $CZ$ errors (both $L=12$). Points are offset horizontally for clarity. The data in (b) and (c) are post-selected on $N_f=L/3$. Error bars are shot noise and mostly smaller than the symbols.}
    \label{fig:halfmeson}
\end{figure}

Gate errors impact the charge readout more significantly than in the whole-meson case. Because the twist operator in Eq.~\eqref{eq:Gc} is a product across all sites, its phase accumulates errors from the entire ring. Consequently, we restrict the twist to a window of just six adjacent sites—one crystal period—and average over all possible window locations (Appendix~\ref{app:hardwaredetails}). In the absence of noise, both operators yield the same quantized charge. This windowed approach requires no post-selection, and a single cycle transports $\Delta Q=0.94$ fermions on 12 qubits and 0.92 on 24 qubits without any gate-error mitigation.

We rerun the circuits using twice the number of $CZ$ gates and perform a linear extrapolation to zero noise. Across two independent 12-qubit loops sharing no qubits, we obtain $\Delta Q=0.992 \pm0.009$ and $0.995 \pm0.008$, yielding a combined $\Delta Q=0.99\pm0.01\,(\mathrm{stat.})$, representing half a meson per cycle [Fig.~\ref{fig:halfmeson}(a)]. For 24 qubits, the extrapolated value is $\Delta Q=0.96\pm0.01\,(\mathrm{stat.})$. While this is closer to one than the uncorrected result, it remains below the noiseless 0.99, possibly because the doubled-noise circuits push the limits of our resolution (Appendix~\ref{app:hardwaredetails}). The pumped charge reverses sign if the field slides in the opposite direction. A loop that shifts the field by one link and then back yields a near-zero result, $\Delta Q=0.03\pm 0.01$, compared to 0.01 in the noiseless simulations. 

\subsection{Exchange of the degenerate ground states}
The crystal itself reveals the origin of the fractional charge. We track the phase of its density wave,
\begin{align}
\mathcal{C}=\frac1L\sum_j\langle n_j\rangle e^{i\pi j/3},
\label{eq:densitywave}
\end{align}
which shifts by $\pi$ as the crystal advances by one cell. In Fig.~\ref{fig:halfmeson}(b), we show the resulting displacement in units of cells, $[\arg\mathcal{C}(\phi)-\arg\mathcal{C}(0)]/\pi$. Following one cycle, the field returns to its starting value, yet the crystal has translated by $0.996\pm0.002$ cells on 12 and $0.992\pm0.003$ cells on 24 qubits [Fig.~\ref{fig:halfmeson}(b)]. The density maxima now occupy the positions of the former minima [Fig.~\ref{fig:halfmeson}(c)], indicating the system has transitioned to the alternate ground state. If we instead initialize the other crystal, with the $X$ gates offset by three links, the identical cycle returns it to the first state. The crystal shifts by $0.998\pm0.002$ cells, and the uncorrected charge of $0.944\pm0.003$ matches that of the first crystal. Thus, both ground states pump half a meson and are swapped by the cycle.

Following two cycles, the displacement reaches $2.01\pm0.01$ and $1.96\pm0.03$ cells for 12 and 24 qubits, respectively, meaning the crystal has returned to its original position. By this point, gate errors have diminished its amplitude to 8\% and 4\% of the initial value, aligning with simulations of random gate errors for $L=12$ (8\%), rendering the pattern nearly invisible in Fig.~\ref{fig:halfmeson}(c) (Appendix~\ref{app:hardwaredetails}). These errors attenuate the density wave without displacing it, so the displacement measurement requires no extrapolation. However, it only constrains the pumped charge up to integer multiples of the meson. The charge data in Fig.~\ref{fig:halfmeson}(a) eliminate this ambiguity for both rings. Together, these observations show the mechanism of the fractional pump: a charge equal to half the smallest gauge-neutral object, transported by a cycle that permutes degenerate ground states.

\section{Testing Sec. II's Rules for $N>2$}
\label{sec:ZN}
\begin{figure}
    \centering
    \includegraphics[width=\linewidth]{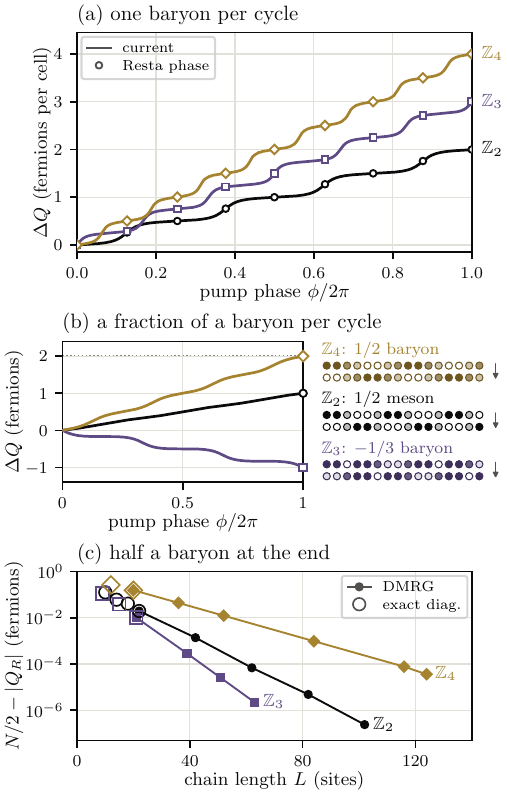}
    \caption{$\mathbb{Z}_N$ chains with the link field as the only control parameter ($t = 1$, Gauss's law solved exactly). (a) Pumped charge along one cycle of a field of period $2N$ links, $h_j = \bar h - \Delta\cos(2\pi j/2N - \phi)$, $\bar h = 2$, $\Delta = 1.8$, at one baryon per cell (rings of $L = 16, 12, 16$ links for $N = 2, 3, 4$, smooth cycle, $T = 2000/t$). Lines show the time-integrated current, open markers the Resta phase. One cycle moves $N$ fermions or one baryon. (b) Fractional baryon pump for $N=2,3$, and 4, with $\bar h=0.45$, $\Delta=0.9$ for $N=2$ and $\bar h=0.6$, $\Delta=0.54$ for $N=3$ and $4$. The crystal slides one cell. The left plot shows the pumped charge along the loop. The right side shows the local density along the chain, for the initial state and after one cycle. (c) Deviation from half a baryon charge at the end of an open SSH chain of baryons that cuts the resonating baryon with $h_w=0.4$ and alternating barriers $h_A=1$, $h_B=3$, against chain length; the deviation approaches zero as the charge approaches half a baryon.  Open markers: ED; filled markers: DMRG.}
    \label{fig:znfigur}
\end{figure}
Section~\ref{sec:UnitofCharge}'s statements hold for general $\mathbb{Z}_N$ LGTs. We test their predictions using the field as the only knob and solving Gauss's law exactly. 

\textit{Whole-baryon pump.} A $\mathbb{Z}_N$ theory with a period-$2N$ unit cell and sliding field, Eq.~\eqref{eq:hslide} with $P=2N$, at half-filling, holds one baryon per cell. We find that one cycle moves exactly $C_b=1$, so $\Delta Q= N$ fermions [Fig.~\ref{fig:znfigur}(a)]. In real time, a cycle with $T=2000/t$ moves $\Delta Q=1.995$, $2.997$, and $3.998$ fermions, consistent with the Resta phase [Fig.~\ref{fig:znfigur}(a)]. The filling per site is exactly the same in all three cases. Therefore, the different quanta are due to the gauge group alone. For $N=2$, this is a second realization of the whole-meson pump, without wells and barriers.

\textit{Fractional baryon pump.} For non-integer $\nu_b$, the LSM argument of Sec.~\ref{sec:UnitofCharge} forbids a unique ground state and Eq.~\eqref{eq:dQNZ} allows a fractional baryon pump. We set $\bar h=0.6$ and $\Delta=0.54$ and place two fermions in each cell, with $P=3$ for $\mathbb{Z}_3$ ($\nu_b=2/3$) and $P=4$ for $\mathbb{Z}_4$ ($\nu_b=1/2$). The ground state is a baryon crystal, spontaneously breaking translation by one cell. Its period is nine links, yielding $g=3$ partners, for $\mathbb{Z}_3$, and eight links, with $g=2$ partners, for $\mathbb{Z}_4$. After one cycle, the field has returned to its initial value, but the crystal has turned into its next partner, shifted by one cell [Fig.~\ref{fig:znfigur}(b), right]. After $g$ cycles, the initial state is restored. One cycle pumps $\Delta Q = -1.00$ $(2.00)$ fermions for $\mathbb{Z}_3$ $(\mathbb{Z}_4)$ [Fig.~\ref{fig:znfigur}(b), left]. The Chern numbers of the degenerate multiplets, $C_f= 2,-3$, and $4$ for $N=2,3$, and 4, confirm $gQ\in N\mathbb{Z}$. The gap above the degenerate manifold stays finite, also in the TDL (Appendix~\ref{app:zn}).

\textit{Fractional edge charge.} The filling rule can also be tested without a pump. We realize an SSH chain of baryons, using blocks of $N$ sites connected by weaker links and separated by alternating barriers. Since $\nu_b$ is odd, exactly one of the two inversion centers is nontrivial. An open chain with an odd number of blocks has a different inversion center at each of its two ends, so only one end cuts the resonating baryon and holds half a baryon, with $|Q_R|=1.0000$ for $\mathbb{Z}_2$ at $L=102$, $1.5000$ for $\mathbb{Z}_3$ at $L\geq51$, and $1.9999$ for $\mathbb{Z}_4$ at $L=116$ (Appendix~\ref{app:zn}). $|Q_R|$ approaches $N/2$ exponentially with the chain length.

\section{Discussion and Outlook}
\label{sec:outlook}
In this paper, we connected charge confinement and topological Thouless pumping, two fundamental phenomena in quantum physics, in one-dimensional $\mathbb{Z}_N$ LGTs. We find that pumped charges come only in whole baryons for unique ground states, while fractional charges require a degenerate manifold that the loop permutes. The same counting also alters the LSM constraint. A unique gapped ground state requires $\nu_b \in \mathbb{Z}$, and an odd $\nu_b$ forces one of the inversion centers to be nontrivial, formulated as a filling rule for topology.

We tested and verified all of the above claims on a $\mathbb{Z}_2$ chain with the string tension as the only knob. Unlike previous realizations of SPT phases in LGTs~\cite{gonzalez2020robust, domanti2026symmetry,
magnifico2019symmetry, magnifico2019zn}, it relies neither on topological matter nor on symmetry breaking of the gauge field. A four-link pattern turns it into an SSH chain of mesons with an inversion-protected SPT phase, characterized by a meson Berry phase, string order, and a twofold degenerate entanglement spectrum. The two distinct phases are separated by a spontaneously symmetry-broken meson crystal for $h_w < \bar h$. Breaking inversion symmetry and looping around the crystal pumps exactly one meson per cell and cycle, while a loop through the crystal is not quantized. Crucially, we demonstrate the topological pump on IBM's Heron r2 superconducting quantum processor and find that the pump transports $\Delta Q=1.98\pm0.01$ ($3.95\pm0.03$) fermions per cell after one (two) cycles.

The fractional meson pump takes this one step further. It transports $\Delta Q=0.99\pm0.01$ fermions per cycle, while swapping the two degenerate ground states of the meson crystal, a transition we track directly on systems of up to 24 qubits. Within this gauge theory, no unique gapped ground state is capable of pumping such a charge. Hence, a fraction of a composite reveals a feature of the many-body ground state, much like the fractional Hall conductance in two dimensions, with Gauss's law here dictating what constitutes the whole.

Our experiment can also serve as a benchmark of the processor, as the charge transported by an adiabatic cycle is fixed by topology and known in advance for any system size without a classical simulation of the circuit. The phase winding of $\langle\mathcal{U}\rangle$ gives the pumped charge, while $|\langle\mathcal{U}\rangle|$ measures the surviving coherent signal. After $1824$ $CZ$ gates on $12$ qubits, the charge agrees with the ideal value to within $2\%$, but the contrast has fallen to $0.10$, versus $0.19$ predicted by a noise model based on an earlier calibration. The pumped charge is thus robust while the visibility decays, exposing errors absent from the model, such as crosstalk, leakage, or calibration drift.

As the field pattern is the only knob, the same protocol works for any platform with programmable local fields. Ultracold atoms could realize both pumps in longer chains, free of Trotter errors, if the string tension of a $\mathbb{Z}_2$ LGT~\cite{Schweizer2019,barbiero2019coupling,PhysRevLett.127.167203} is tunable link by link. Individually addressed trapped ions~\cite{tan2021domain} would supply the link-dependent field, implementing the dual chain of Eq.~\eqref{eq:H_dual} digitally. Qudit processors~\cite{Ringbauer2022,Meth2025} would reach $\mathbb{Z}_3$ ($\mathbb{Z}_4$), where one cycle moves a third (half) of a baryon.

Swapping the ground states also provides a route to fractional excitations. A domain wall separating the two meson crystals is expected to carry a single fermion, or half a meson. Building such walls and transporting them via the pump would enable the study of fractional charges in this gauge theory using the same circuits. Furthermore, the counting logic from Sec.~\ref{sec:UnitofCharge} relies only on a cut through the system, remaining valid in any dimension. In two dimensions, the degeneracy might also arise from topological order, meaning the fractional pumping of composites could serve as a probe to detect it~\cite{leonard2023realization}.

While confinement is traditionally viewed as a restriction, our findings demonstrate that it also governs topological rules. Specifically, Gauss's law restricts a unique gapped ground state to pumping only whole composites, so the half meson we detect on quantum hardware signals a degenerate ground state.

\begin{acknowledgments}
We thank Fabian Grusdt and Gaia De Paciani for helpful discussions. We acknowledge the use of IBM Quantum services for this work; the views expressed are those of the authors and do not reflect the official policy or position of IBM or the IBM Quantum team. ICFO-QOT group acknowledges support from:
MCIN/AEI (PGC2018-0910.13039/501100011033,  CEX2019-000910-S/10.13039/501100011033, Plan National STAMEENA PID2022-139099NB, I00, project funded by MCIN/AEI/10.13039/501100011033 and by the “European Union NextGenerationEU/PRTR" (PRTR-C17.I1), FPI); Fundació Cellex; Fundació Mir-Puig; 
Generalitat de Catalunya (European Social Fund FEDER and CERCA program);
Barcelona Supercomputing Center MareNostrum (FI-2023-3-0024); 
EU funding  (EU Horizon 2020 FET-OPEN QU-ATTO, 101168628, HORIZON-CL4-2022-QUANTUM-02-SGA  PASQuanS2.1). 

\end{acknowledgments}

\section*{Data Availability}
The data that support the findings of this article are available from the authors upon reasonable request.

\section*{AI Use Disclosure}
We used Claude (Anthropic; Opus 5.5 and 5.6) throughout this work. It helped to write and debug code for the numerical simulations and their analysis and the Blender code for Fig.~\ref{fig:cartoon}. The authors checked the code independently.

\begin{appendix}
\section{Derivations}
\label{App:Derivations}

\textit{Twist identity.} Using the commutation relation $EU=\omega UE$, we find that $E_l^\dagger U^\dagger_lE_l=\omega U^\dagger_l $. Each hop across $\Sigma$ has exactly one $U_l^\dagger, \; l \in \Sigma$, while the electric field term is diagonal in $e_l$. This gives Eq.~\eqref{eq:thooft}. As $E_\Sigma$ is unitary and $[G_l, E_l]=0$, $H_N(a)$ and $H_N(a+2\pi/N)$ have the same physical spectrum. 

\textit{Chern number.} Let $\ket{\psi(a,\phi)}$ be a unique and gapped ground state on the whole torus $(a,\phi) \in [0,2\pi)\times [0, 2\pi)$. The number of fermions pumped through $\Sigma$ per cycle and averaged over the twist is given by the Chern number $C_f= \tfrac{1}{2\pi}\int_0^{2\pi}da\int_0^{2\pi}d\phi\,F$ with the gauge-invariant Berry curvature $F=i(\langle\partial_a\psi|\partial_\phi\psi\rangle - \mathrm{c.c.})$. (i) We know that $E_\Sigma^\dagger\ket{\psi(a,\phi)}$ is a physical eigenstate of $H_N(a+2\pi/N)$ with ground-state energy [Eq.~\eqref{eq:thooft}] and therefore uniqueness gives $\ket{\psi(a+2\pi/N,\phi)}=e^{i\chi(a,\phi)}E_\Sigma^\dagger\ket{\psi(a,\phi)}$. (ii) As $E_\Sigma$ is a fixed unitary, independent of $(a,\phi)$, $F(a+2\pi/N,\phi)=F(a,\phi)$, so $C_f=NC_b$ with $C_b= \tfrac{1}{2\pi}\int_0^{2\pi/N}da\int_0^{2\pi}d\phi\,F$. (iii) A closed torus is formed by gluing the ends of a strip,
$a=0$ and $a=2\pi/N$, with $E_\Sigma$. $C_b$ is an integer, more specifically the winding number of $e^{-i\chi(0,\phi)}$ relating the two edges, following the standard argument~\cite{niu1985quantized,kohmoto1985topological}. For a gapped multiplet with projector $P(a,\phi)$, the same holds with $P(a+2\pi/N,\phi) = E_\Sigma^\dagger P(a,\phi)E_\Sigma$ and steps (ii) and (iii) hold for the trace of the non-Abelian Berry curvature of $P$. Therefore, the Chern number of the manifold, counting the fermions pumped by all $g$ states, is $N$ times an integer. For each state carrying $Q$ fermions through $\Sigma$, this yields $gQ\in N\mathbb{Z}$.

\textit{LSM.} A hop across a link raises $\sum\nolimits_{i} x_in_i$  by one, unless it is across the seam, in which case it lowers it by $L-1$, giving an extra factor $\omega^{-1}$. Across the seam, the hop also lowers $e_r$ by one, such that $E_r^{-1}$ contributes $\omega$. It follows that $\mathcal{U}_r c_{j+1}^\dagger U^\dagger_j c_j \mathcal{U}_r^\dagger= e^{2\pi i/(NL)}c_{j+1}^\dagger U^\dagger_j c_j$ on \textit{every} link, so $\mathcal{U}_r$ inserts a uniform twist and $\langle\mathcal{U}_r^\dagger H \mathcal{U}_r\rangle-E_0=O(1/L)$. 

With $\mathcal{T}$ the translation by one site, $\mathcal{T}(\sum_ix_in_i)\mathcal{T}^{-1}= \sum_ix_in_i -N_f+Ln_{r+1}$ as a fermion that moves across the seam into site $r+1$ comes from $x=L-1$ and not from $x=-1$. Therefore, the exponential acquires $e^{-2\pi iN_f/(NL)}\omega^{n_{r+1}}$ and $\mathcal{T}E_r^{-1}\mathcal{T}^{-1}=E_{r+1}^{-1}=E_r^{-1}\omega^{-n_{r+1}}$. It follows that $\mathcal{T}\mathcal{U}_r\mathcal{T}^{-1}= e^{-2\pi iN_f/(NL)}\mathcal{U}_r$. For translation by one cell of $L/M$ sites, the exponential becomes $e^{-2\pi i\nu_b}$, counting baryons instead of fermions.

\textit{Sum rule.} Let $r_1$ and $r_2=r_1+K/2$ be the two inversion centers of a $K$-site unit cell and $\alpha=2\pi/N$. Assuming a unique and gapped ground state throughout the twist cycle, the baryon Berry phase is given by
\begin{align}
\gamma(r)={}&i\int_0^\alpha da\,
\langle\psi_r(a)|\partial_a\psi_r(a)\rangle\\\notag
&+\arg\langle\psi_r(0)|E_r|\psi_r(\alpha)\rangle
\pmod{2\pi}.
\end{align}
Inversion about $r$ reverses the twist and maps $E_r\rightarrow E_r^\dagger$, quantizing $\gamma(r)$ to $0$ or $\pi$.

Moving the twist from $r_1$ to $r_2$ amounts to a unitary transformation $V(a)=e^{-ia\hat D}$, where $\hat D=\sum_{j=r_1+1}^{r_2}n_j$. Thus, $H_{r_2}(a)=V(a)H_{r_1}(a)V^\dagger(a)$ and we choose
$\ket{\psi_{r_2}(a)}=V(a)\ket{\psi_{r_1}(a)}$. By Gauss's law, $V(\alpha)=E_{r_1}E_{r_2}^\dagger$ on the physical Hilbert space, such that the endpoint contributions to both Berry phases coincide. Using $V^\dagger\partial_a V=-i\hat D$, we obtain
\begin{align}
    \gamma(r_2)-\gamma(r_1)
    =\int_0^\alpha da\,\langle\hat D\rangle_a
    \pmod{2\pi}.
\end{align}
Inversion about $r_1$ maps the interval to the adjacent half cell and $a$ to $-a$. Since a full unit cell contains $N\nu_b$ fermions on average and the density is periodic in $a$ with period $\alpha$, we have $\langle\hat D\rangle_a+ \langle\hat D\rangle_{\alpha-a}=N\nu_b$. Consequently,
\begin{align}
    \gamma(r_2)-\gamma(r_1)
    =\frac{\alpha}{2}N\nu_b
    =\pi\nu_b\pmod{2\pi}.
\end{align}
Since both Berry phases are quantized by inversion, this gives Eq.~\eqref{eq:sumrule}.

\section{Numerics}
\label{app:numerics}
\textit{Dual chain.} We solve Gauss's law exactly and use the dual chain
\begin{align}
  H_{\rm dual} = -\frac{t}{2}\sum_{j=0}^{L-1}\bigl(1 - X_{j-1}X_{j+1}\bigr)Z_j
               - \sum_{j=0}^{L-1} h_j X_j ,
  \label{eq:H_dual}
\end{align}
with indices taken modulo $L$ on rings, $X_i = \sigma_i^x$ and $Z_{i}=-i\tilde{\gamma}_i\sigma^z_i\gamma_{i+1}$, where $\gamma_i=c_i^\dagger + c_i$ and $\tilde{\gamma}_i = i(c_i^\dagger-c_i)$ are Majorana operators. As $n_j= (1-X_{j-1}X_{j})/2$, fermions are domain walls in this formulation~\cite{borla2020confined}. 

\textit{Phase diagram.} We perform iDMRG on the infinite dual chain with the chemical potential set to the middle of the half-filling window of ring ED ($L=16$) and bond dimension up to $\chi=512$. We check half-filling at every point. The symmetry $d\rightarrow-d$ was checked to machine precision with iDMRG at $d=\pm0.05, \pm0.3,\pm0.6$. For $h_w>\bar h$, the line $d=0$ is first order. We obtain $\partial E/\partial d$ per cell from the iDMRG ground state through the Hellmann--Feynman theorem, $\partial E/\partial d=\bar h\langle\sigma^x_A-\sigma^x_B\rangle$, checked against finite differences of $E$ between $d=0$ and $0.05$. Since $E(d)=E(-d)$, the jump across $d=0$ is $2\bar h|\langle\sigma^x_A-\sigma^x_B\rangle|_{d\to0^+}$. It vanishes for $h_w<\bar h$, where the crystal has $\langle\sigma^x_A\rangle=\langle\sigma^x_B\rangle$, and is finite above, from $1.90$ at $h_w=1.1$ to $3.81$ at $h_w=2$, while $\xi$ stays finite ($21.7$ and $1.5$). At the uniform point $h_w=\bar h$, $d=0$, the model is the uniform $\mathbb{Z}_2$ LGT, whose half-filled ground state is a Luttinger liquid of mesons with central charge $c=1$~\cite{borla2020confined,kebrivc2023confinement}. Our iDMRG does not converge there: $\xi=74$, $177$, ${\approx}420$, and $1132$ at $\chi=32$, $64$, $128$, and $256$ keeps growing with $\chi$, and at $\chi=512$ the state does not stay at half-filling. We therefore take $c=1$ from Refs.~\cite{borla2020confined,kebrivc2023confinement} rather than from our own data.

\textit{Diagnostics.} The meson Berry phase was computed on rings of $L=16,20$ with ED and 24 values of $\theta$. For the string order, we used iDMRG ($\chi=512$) at block length $\ell =400$, converged in $\ell$ to $10^{-6}$ for $\ell>20$ (except near $d_c$). The entanglement spectrum was checked using finite DMRG ($\chi=512$) on open chains at half-filling. The cut goes through the central barrier ($A$: $L=60$, $B$: $L=64$), and entanglement energies are given by $\epsilon_i= -\ln \lambda_i$, where $\lambda_i$ are the eigenvalues of the reduced density matrix of the half-cut chain. 

\textit{Pump.} We located the crystal boundary at $d_c=0.02135(5)$ using finite-entanglement scaling of $\xi$ with VUMPS for $\chi=12$--$192$. We perform iTEBD on the infinite dual chain with $\chi=192$ with time steps of $0.1/t$ (smooth) and $0.05/t$ (gap-adapted). For the whole-meson pump, $\chi=64$ is converged: $\chi=64$, $128$, $192$, and $256$ give the same $\Delta Q$ to $10^{-6}$ ($1.999622$ gap-adapted, $1.998685$ smooth), with an accumulated truncation error below $4\times10^{-7}$. The convergence for the fractional pump is given in Appendix~\ref{app:zn}.

\section{Pump schedules, heating, errors}
\label{App:pumpschedule}
\textit{Schedule.} All pumps parametrize one cycle by $s=t/T\in [0,1]$. The drive in the smooth schedule 
\begin{align}
    \phi(s)= 2\pi s - \sin(2\pi s)
    \label{eq:phiofs}
\end{align}
is switched on and off without a kick (due to $\dot{\phi}=0$ for $s=0,1$). For the gap-adapted schedule, we first construct an intermediate schedule $\phi_{\mathrm{ad}}(s)$ that keeps the estimated adiabaticity parameter constant:
\begin{align}
\mathcal{A}(\phi_{\mathrm{ad}}) = \dot{\phi}_{\mathrm{ad}} \sum_{n=1,2} \frac{|\langle n|\partial_\phi H|0\rangle|} {(E_n-E_0)^2} = \text{const.}
    \label{eq:adiabaticity}
\end{align}

We only keep the two lowest excitations because matrix elements to the first one can vanish by symmetry on rings. The matrix elements and gaps are calculated from exact diagonalization on rings ($L=16$) at 129 equally spaced values of $\phi$, interpolated linearly, and composed with the smooth schedule of Eq.~\eqref{eq:phiofs}, such that the drive again starts and ends at zero speed:
\begin{align}
    \phi(s)=\phi_{\mathrm{ad}}\left(
    s-\frac{\sin(2\pi s)}{2\pi}\right).
\end{align}
The total time of one cycle is $T$. The schedule slows down around $\phi=\pi/2$ and $\phi = 3\pi/2$. Here, the matrix element of $\partial_\phi H$ is largest. 

\textit{Meson pump, adiabaticity, and heating.} For $d_0=0.7$, $\varepsilon_0=0.15$ ($h_w=0.2$, $\bar h=0.5$), the smooth schedule moves $\Delta Q=1.999$ fermions per cell at $T=640/t$, the gap-adapted schedule $\Delta Q=2.000$ already at $T=120/t$ (iTEBD, $\chi=192$). The energy absorbed per cell over one cycle, $E_{\rm abs}=\langle H(0)\rangle_{\psi(T)}-E_0$, is $1.6\times10^{-7}$ for the gap-adapted run [Fig.~\ref{fig:topology}(b), inset].

\textit{Loop through the crystal.} For $d_0=0.02<d_c$, the cycle crosses the $\varepsilon=0$ line inside the crystal, where the two crystals exchange their order in energy. As the state cannot follow this level crossing in the TDL, no finite cycle time is adiabatic. The result depends on the starting ground state, $\Delta Q=1.41$ and $\Delta Q=1.92$ (both $\pm 0.05$), and $E_{\rm abs}$ is almost four orders of magnitude larger than for the loop around the crystal. 

\textit{Fractional meson pump.} Using the three-link pattern from Eq.~\eqref{eq:hslide}, $\bar h=0.45$ and $\Delta=0.9$ ($t=1$), the doublet $\{A,B\}$ stays gapped for the whole loop. On rings of $L=12$ and $L=18$, the doublet $\{A,B\}$ has the Chern number $C_f=2$ over one cycle and is separated from the excited states by a gap of at least $0.24t$ and $0.22t$, respectively. The infinite chain moves $\Delta Q=0.9999$ fermions per cycle (iTEBD, $\chi=192$, $T=400/t$) and ends in crystal $B$. Gaps and convergence are discussed in Appendix~\ref{app:zn}.

\section{Hardware details}
\label{app:hardwaredetails}
\textit{Circuit.} After a Hadamard on every qubit, the dual Hamiltonian, Eq.~\eqref{eq:H_dual}, reads 
\begin{align}
    H_{\mathrm{dual}} = \underbrace{-\frac{t}{2}\sum_j X_j - \sum_j h_j Z_j}_{H_A} + \underbrace{\frac{t}{2}\sum_j K_j}_{H_B},
\end{align} 
with $K_j = Z_{j-1}X_jZ_{j+1}$ and $[K_i,K_j]=0$ for all $i,j$. Using $Ue^{-iaX_j}U^\dagger=e^{-iaK_j}$ with $U=\prod_jCZ_{j,j+1}$, we can realize every second-order Trotter step using only single-qubit rotations and $2L$ $CZ$ gates with depth 4 per step. The field then enters through single-qubit rotations. The fermion-number error due to Trotterization is below 1\% for $\tau=0.5/t$.

\textit{State preparation and ramp.} We apply $X$ gates on every link $4j+1$. Therefore, our initial state is a meson with the string over the $A$ barrier. To turn the product state into the ground state of the initial Hamiltonian, for $L=12$, four Trotter steps with the angles
\begin{align*}
    t\tau&=(0.412,0.408,0.494,0.396),\\
    h_w\tau&=(0.964,0.521,0.254,0.248),\\
    h_A\tau&=(0.019,-0.580,0.097,-0.187),\\
    h_B\tau&=(0.840,0.677,0.488,0.486)
\end{align*}
are applied (weight $0.99$). The angles come from numerical optimization. The pump follows the gap-adapted schedule with $T=18/t$, $s\rightarrow s-\sin(2\pi s)/4\pi$, and $\tau=0.5/t$. For $L=20$, a pinning field $h_\text{pin}=2$ is applied to all other links, $h_j\rightarrow h_j(0)+(1-s)h_\text{pin}$, while the hopping is ramped as $t\rightarrow st$ with $s(\tau')=\sin^2(\pi\tau'/2T_r)$, $T_r=10/t$, and $T=30/t$. 

\textit{Device and execution.} We used the 12-qubit loop (qubits 51--55, 59, 75--71, 58) and a 20-qubit loop (qubits 51--55, 59, 75--73, 79, 93--89, 78, 69--71, 58) of \texttt{ibm\_kingston} [Fig.~\ref{fig:implementation}(a)]. The median $CZ$ error on the edges of the loops was $1.3\times10^{-3}$ $(1.8\times 10^{-3})$ for $L=12$ (20) and the median readout error $1.4\times10^{-2}$ $(1.0\times 10^{-2})$ for $L=12$ $(20)$, with median $T_1=285\,\mu$s $(277\,\mu$s) and $T_2=153\,\mu$s ($146\,\mu$s). We apply Pauli twirling of the two-qubit layers, measurement twirling, and dynamical decoupling, but no readout-error mitigation.

\textit{Readout of the pumped charge.} We measure the qubits in the $Z$ basis and post-select on $N_f=L/2$ [fraction kept in Fig.~\ref{fig:implementation}(c)]. We can calculate the twist operator from Eq.~\eqref{eq:Gc} for $N=2$ and seam $r=L-1$ as a shot average, since the operator is diagonal in this basis. Statistical errors are taken from a bootstrap over shots. 

\textit{Contrast and noise model.} A noise model built from Qiskit's \texttt{FakeKingston}, a calibration snapshot of \texttt{ibm\_kingston} from 15 April 2026 and not the calibration of the run, follows the decay of the contrast but overestimates it. It contains the snapshot's per-gate depolarizing and thermal-relaxation errors and its per-qubit readout errors, is averaged over 200 trajectories, and was evaluated on the loop of the run with the snapshot's calibration (median $CZ$ error $1.5\times10^{-3}$, readout error $1.3\times10^{-2}$); it includes no twirling, dynamical decoupling, crosstalk, or leakage.

\textit{Fractional pump.} The Trotter step uses the same gates as for the whole-meson pump but with $\tau=0.6/t$ and $\phi$ increasing at constant speed. We apply $X$ gates on the links $6j$, followed by two Trotter steps with the angles $t\tau=(0.396,0.494)$ and $h_j\tau=(-0.790,1.024,0.916)$, $(-0.526,0.764,0.903)$ for $j\bmod3=0,1,2$. These come from numerical optimization on $L=12$ such that the state stays close to the sliding crystal. This replaces the ramp and needs 48 $CZ$ gates for $L=12$. The circuits require 768 $CZ$ gates for one cycle and 1488 for two on $L=12$, and 1536 and 2976 on $L=24$. The noiseless circuit reaches $\Delta Q=0.998$ and $1.996$ fermions after one and two cycles on $L=12$, and $0.990$ and $1.995$ on $L=24$ (whole ring, forward loop). The Trotter error leaves $2\%$ of the noiseless shots outside $N_f = L/3$ after one cycle and $4\%$ after two ($L=12$). The fields are the same as for the $\mathbb{Z}_2$ pump in Fig.~\ref{fig:znfigur}(b).

\textit{Runs of the half-meson pump.} For 12 qubits, we ran one cycle on two loops with normal and doubled $CZ$ noise, one cycle from the other crystal, prepared with $X$ gates on the links $6j+3$ (20\,000 shots per circuit each), and two cycles on the first loop (25\,000 shots). On 24 qubits, we ran two cycles (25\,000 shots) and, on the same loop, one cycle with normal and doubled $CZ$ noise (3500 shots). The first 12-qubit loop consists of the qubits 11--15, 19, 35--31, 18; the second one, also used for the other crystal, of the qubits 51--55, 59, 75--71, 58; the 24-qubit loop of the qubits 29--33, 39, 53--55, 59, 75--67, 57, 47--49, 38. The median $CZ$ error was $2.0\times10^{-3}$ on the first, $1.5\times10^{-3}$ on the second, and $1.6\times10^{-3}$ on the 24-qubit loop, and the median readout error $1.5\times10^{-2}$, $1.3\times10^{-2}$, and $(0.8\text{--}0.9)\times10^{-2}$. Twirling and dynamical decoupling are the same as above. After one cycle, $42\%$ to $49\%$ ($L=12$) and $22\%$ ($L=24$) of the shots satisfy $N_f=L/3$, and $32\%$ and $14\%$ after two. Without post-selection, the displacement of the crystal after one cycle changes by about $0.01$ cells or less. We state half the difference between the forward and the reverse loop. This removes a small shift of the measured charge that does not depend on the direction of the pump. It is largest for the first run on the second loop, where the uncorrected charge is $0.958\pm0.004$ forward and $-0.930\pm0.004$ backward. We repeated the one-cycle run on the second loop with $W=6$ and the analysis fixed beforehand (normal and doubled $CZ$ noise, 20\,000 shots per circuit). It gives $\Delta Q=0.957\pm0.002$ without and $0.988\pm0.006$ with extrapolation, in agreement with the initial runs.

\textit{Charge from a window.} For a window of $W$ sites that begins at site $a$, we evaluate
\begin{align}
  \mathcal{U}^{(W)}_a=Z_{a+W-1}\exp\Big(\frac{i\pi}{W}\sum_{x=0}^{W-1}x\,n_{a+x}\Big),
  \label{eq:window}
\end{align}
where $Z_{a+W-1}$ denotes the operator on the link to the right of site $a+W-1$. When $W=L$, this reduces to the operator of Eq.~\eqref{eq:Gc} with $N=2$. We average $\langle\mathcal{U}^{(W)}_a\rangle$ across all windows sharing the same $a\bmod6$, track the six phases $\theta_a$ throughout the cycle, and extract $\Delta Q=\frac{1}{6\pi}\sum_{a=0}^{5}\Delta\theta_a$. Whenever a cycle shifts the crystal by one cell, it permutes the six phases modulo $2\pi$, so $\Delta Q$ stays quantized for any $W$. The window was introduced only after the initial runs, but the result does not depend on its width. For $W=3,4,6,8,9,10$, and $12$, the extrapolated charge lies between $0.979$ and $0.995$ in all three 12-qubit runs, with statistical errors of at most $0.016$. We use $W=6$, matching the period of the crystal, and retain all shots. In the noiseless circuit, the forward loop yields $\Delta Q=0.998$ for $L=12$ and $0.995$ for $L=24$, versus $0.998$ and $0.990$ when $W=L$. In the experiment, $W=L$ combined with post-selection produces uncorrected values of $0.903\pm0.005$ and $0.913\pm0.004$ on the two 12-qubit loops, $0.99\pm0.02$ on both after extrapolation, and $0.755\pm0.007$ on 24 qubits. Over two cycles, the window returns $1.940\pm0.008$ on 12 and $1.870\pm0.010$ on 24 qubits without extrapolation.

\textit{Noise extrapolation.} To double the $CZ$ noise, we repeat the $CZ$ layer in one half of each Trotter step three times. The extrapolated result equals twice the normal-noise value minus the doubled-noise value. In a simulation that inserts a random two-qubit Pauli error with probability $3.4\times10^{-3}$ after each $CZ$ gate, a single parameter reproduces, after one cycle of the initial runs, the uncorrected charge on $L=12$ for the window ($0.938$, measured $0.939$ and $0.944$) and for the whole ring ($0.91$, measured $0.90$ and $0.91$), the twist-operator contrast ($0.34$, measured $0.34$), and the kept fraction ($0.44$, measured $0.42$). Extrapolating the simulated window charge yields $0.989$ rather than the noiseless $0.998$, implying a systematic error of roughly $0.01$. For the whole ring, the loss increases with $L$: the simulation returns $0.77\pm0.02$ on $L=24$ (measured $0.755$), where the linear extrapolation is no longer trustworthy. The density-wave displacement is unaffected by the noise, amounting to $1.002\pm0.004$ cells after one cycle on $L=24$ in the same simulation.

On 24 qubits, the window yields $\Delta Q=0.918\pm0.002$ (25\,000 shots) and $0.925\pm0.004$ (3500 shots) uncorrected, $0.895\pm0.009$ at doubled noise, and $0.955\pm0.013$ after extrapolation, lying three standard deviations below the noiseless value. Doubling the $CZ$ noise introduces an additional loss of merely $0.030\pm0.010$, even though the loss at normal noise reaches $0.068$. On 12 qubits, the two are consistent ($0.054$ and $0.058$ on the first loop, $0.051$ and $0.053$ on the second). Possible explanations include errors that do not scale with the number of $CZ$ gates, such as readout errors, a saturation of the loss once the signal has nearly vanished, and the limited number of shots. The linear extrapolation consequently undercorrects. We therefore base the reported pumped charge on the 12-qubit data.

\textit{Density after two cycles.} In Fig.~\ref{fig:halfmeson}(c), the density following two cycles appears nearly uniform. Gate errors push each site toward the mean value of $1/3$, the average fixed by the post-selection. Sites 0 and 1, where the maxima originally sat, nonetheless exceed sites 3 and 4 by $0.054\pm0.004$ on $L=12$ and $0.026\pm0.004$ on $L=24$, corresponding to 14 and 6 standard deviations, whereas after a single cycle the ordering is reversed. The noiseless circuit yields $0.68$, while the simulation including $CZ$ errors gives $0.06$ ($L=12$). The crystal has therefore returned to its original position, albeit with a strongly diminished contrast.

\section{$\mathbb{Z}_N$ chains}
\label{app:zn}
We again solve Gauss's law explicitly, meaning a site holds a fermion if $e_l-e_{l-1}\equiv1\pmod N$ and no fermion for $e_l-e_{l-1}\equiv0\pmod N$. Other values are not possible for spinless fermions and are therefore excluded. This leaves the link fields as the only variables. Chern numbers are computed by the Fukui--Hatsugai--Suzuki method~\cite{fukui2005chern} on the $(a,\phi)$ torus, with the sign convention $C=\Delta Q$, the charge moved in $+x$.

\textit{Integer pumps.} A field of period $2N$ links, $h_j(\phi)=\bar h-\Delta\cos(2\pi j/2N-\phi)$ with $\bar h=2$, $\Delta=1.8$, at one baryon per cell, has a unique gapped ground state along the whole slide, with $C_f=2,3,4$ and minimum gaps $0.883t$, $0.437t$, $0.328t$ for $N=2,3,4$. Real-time evolution with the smooth schedule at $T=2000/t$ moves $\Delta Q=1.995$, $2.997$, $3.998$ for $\mathbb{Z}_2$ ($L=16$), $\mathbb{Z}_3$ ($L=12$), and $\mathbb{Z}_4$ ($L=16$). A cycle ten times faster ($T=200/t$) is not adiabatic ($\Delta Q=1.52$ for $\mathbb{Z}_3$, $2.75$ for $\mathbb{Z}_4$).

\textit{Fractional pumps.} We use $\bar h=0.45$ and $\Delta=0.9$ in Eq.~\eqref{eq:hslide} for $\mathbb{Z}_2$ and $\bar h =0.6$ and $\Delta=0.54$ for $\mathbb{Z}_3$ and $\mathbb{Z}_4$. Extrapolating the smallest gap along the cycle above the degenerate ground state for $L\to \infty$ gives $0.17t$--$0.18t$ for $\mathbb{Z}_2$ and $0.14t$--$0.15t$ for $\mathbb{Z}_3$, depending on the fit. For $\mathbb{Z}_4$, the gap is converged at $0.21t$. The pumped charges are obtained with iTEBD on the infinite chain and the smooth schedule. Gauss's law and $N_f$ are conserved exactly by labeling every Schmidt state with the number of fermions to its left, fixing $e_j$. We use $T=400/t$, $2000/t$, and $1000/t$ for $N=2$, $3$, and $4$ with time steps of $0.025/t$, $0.05/t$, and $0.025/t$ with bond dimension $\chi=192$. Smaller bond dimensions ($\chi=96$ for $N=2$, $64$ for $N=3$ and $4$) change $\Delta Q$ by less than $10^{-5}$, $2\times10^{-4}$, and $10^{-5}$. Varying the duration (up to twice the values above) and the time step ($0.025/t$ or $0.05/t$) at these smaller bond dimensions changes $\Delta Q$ by less than $2\times10^{-4}$, $3\times10^{-4}$, and $5\times10^{-4}$. For $N=3$, the initial state needs a longer imaginary-time evolution, which changes $\Delta Q$ by $6\times10^{-4}$.

\textit{Half-baryon end charges.} We look at open chains of $2M+1$ blocks of $N$ sites with field $h_w=0.4$ inside a block and barriers $2\mp1$, with one baryon per cell. We fix the boundary electric fluxes to zero and work in the sector $N_f=NM$. The right end charge is defined relative to the bulk density $\rho=1/2$ as
\begin{align}
    Q_R=\sum_{j=0}^{L-1}w_R(j)
    \left(\langle n_j\rangle-\frac12\right),
\end{align}
where $w_R(j)$ increases linearly from zero to one over one unit cell centered at the middle of the chain. We get the left end charge $Q_L$ by substituting $w_R(j)$ with $1-w_R(j)$. Since $L=N(2M+1)$, the total excess charge is fixed to $Q_L+Q_R=-N/2$. We find that this deficit localizes at the boundary terminating at the nontrivial inversion center.
The magnitude of the charge $|Q_R|$ at the boundary that cuts the resonating baryon is $0.874$, $0.940$, $0.959$, $0.980$ for $\mathbb{Z}_2$ ($L=10$--$22$), $1.388$, $1.462$, $1.490$ for $\mathbb{Z}_3$ ($L=9$--$21$), and $1.737$, $1.845$ for $\mathbb{Z}_4$ ($L=12,20$), approaching $N/2$. Since the boundary charge is defined modulo $N$, a deficit of half a baryon is equivalent to an excess of half a baryon.

\end{appendix}

\bibliography{references}% Produces the bibliography via BibTeX.

\end{document}